\documentclass[10pt,journal,compsoc]{IEEEtran}
\usepackage{amsmath,amsfonts}
\usepackage{algorithm}
\usepackage{algpseudocode}
\usepackage{array}
\usepackage[caption=false,font=normalsize,labelfont=sf,textfont=sf]{subfig}
\usepackage{textcomp}
\usepackage{stfloats}
\usepackage{url}
\usepackage{verbatim}
\usepackage{makecell}
\usepackage{graphicx}
\usepackage[numbers,sort&compress]{natbib}
\usepackage{booktabs}
\usepackage{multirow}
\usepackage{xcolor}
\usepackage{amssymb}
\newtheorem{theorem}{Theorem}

\newtheorem{assumption}{Assumption}

\begin{document}

\title{Predicting Brain Functional Connectivity beyond Population Mean from SNP Profile}

\author{Amashi~Niwarthana,
        Yves Samson Li,
        and~Jagath~C.~Rajapakse
\IEEEcompsocitemizethanks{\IEEEcompsocthanksitem The authors are with the College of Computing and Data Science, Nanyang Technological University, Singapore.\protect\\
E-mail: asjagath@ntu.edu.sg}}

\markboth{}%
{Niwarthana \MakeLowercase{\textit{et al.}}: Predicting Brain Functional Connectivity beyond Population Mean from SNP Profile}

\IEEEtitleabstractindextext{%

\begin{abstract}
Predicting individual functional connectivity (FC) matrices from single-nucleotide polymorphisms (SNPs) is a challenging problem of structured matrix prediction under severe underdetermination. We identify \emph{collapse-to-mean} --- the failure of models to predict subject-specific FC deviations from the population mean --- as a failure mode that is often invisible under standard evaluation metrics. We make four contributions in predicting FC from SNP profiles: (1) a conditional sparse-recovery analysis characterising the sample requirements for genetic-weight estimation under observed latent factors; (2) a synthetic benchmark with controlled heritability, linkage disequilibrium structure, and full ground truth for auditing the method; (3) a lightweight auxiliary loss, the Factor Reconstruction Head (FRH), that mitigates collapse-to-mean by supervising the encoder's mean-pooled representation using genetic factor scores or polygenic-score targets; and (4) the centred signal gap $\Delta$, an evaluation metric that exposes failures masked by standard correlation metrics. On synthetic data at low signal-to-noise ratios, the FRH improves $\Delta$ compared with a standard Transformer. On ADNI ($N=184$), with the auxiliary-loss weight selected from synthetic data alone, the FRH achieves $\Delta=0.00379\pm0.00049$ at $R=11$ regions over five seeds; a full-pipeline permutation test gives $p=0.0196$ (50 permutations). The secondary $R=116$ analysis yields $\Delta=0.01647\pm0.00372$. Matched random-target, MLP and low-rank controls do not reproduce the positive signal gap. The real-data effect is small, but demonstrates the value of centred evaluation and genetically informed auxiliary supervision in this weak-signal setting. \footnote{Code is provided in the supplementary material.}

\end{abstract}

\begin{IEEEkeywords}
Imaging genetics, functional connectivity prediction,
single-nucleotide polymorphisms, polygenic scores,
auxiliary learning, structured prediction
\end{IEEEkeywords}
}

\maketitle

\IEEEdisplaynontitleabstractindextext

\IEEEpeerreviewmaketitle

\section{Introduction}

Predicting structured matrix-valued outputs from high-dimensional discrete inputs under severe underdetermination is an open problem in machine learning. It arises across genomics, drug response modelling, and clinical imaging. In each setting, the input is combinatorial, high dimensional (number of features $P \gg N$ number of samples), and heavily correlated, while the output is not a flat vector but a structured object with hard geometric constraints. Functional brain connectivity (FC) prediction from single-nucleotide polymorphisms (SNPs) is a canonical hard instance of this problem class. Twin studies estimate that SNPs explain 5--20\% of the variance in resting-state FC \citep{ge2017heritability, colclough2017heritability,tissink2023genetic}, establishing that the genetic signal is real and has impact on brain connectivity. Yet it is statistically marginal at the cohort sizes achievable in neuroimaging ($N \sim 10^2$--$10^3$), making it an ideal stress test for methodology designed for the low-signal, high-structure regime.

Standard evaluation metrics based on raw subject-wise FC correlation cannot distinguish a model that has learned individual-specific predictions from one that simply outputs the same average brain for every subject. We call this \emph{collapse-to-mean}, and four compounding factors make it hard to escape: (1)~SNP genotypes in $\{0,1,2\}^P$ with $P\gg N$ and linkage-disequilibrium (LD) correlations are incorrectly modelled as i.i.d.\ continuous features by most methods; (2)~FC matrices are Positive Semi-Definite (PSD) objects on a Riemannian manifold, not flat vectors; (3)~shared population-mean FC dominates raw subject-wise correlation, masking genuine subject-specific predictions; and (4)~multi-cohort data introduces simultaneous \emph{genetic} and \emph{instrumental} distribution shift that can mix up biological and scanner-related variation.

To our knowledge, existing approaches have not jointly addressed these issues in SNP-to-FC matrix prediction, particularly the evaluation of collapse-to-mean. 
Connectome-based predictive modelling and graph-based
methods~\citep{shen2017using,li2021braingnn,kan2022brain}
operate on functional connectivity representations,
while fMRI-based models such as SwiFT~\citep{kim2023swift}
and BrainLM~\citep{caro2023brainlm} learn from functional
imaging data rather than genetic inputs. GWAS~\citep{international2009common,bulik2015ld}
primarily targets scalar phenotypes. These approaches
do not directly evaluate collapse-to-mean in SNP-to-FC
matrix prediction.

We make four contributions in this work:
\begin{enumerate}
\item A conditional analysis of sparse genetic-weight recovery. We characterise the sample requirements for estimating genetic weights from observed latent factor responses, with error governed by $s\log(PK)/N$, SNP design conditioning, and noise. A calibrated synthetic reference near $h^2\approx0.08$ at $N=600$, $K=5$, $P=5{,}000$ illustrates the difficult regime; it is not a real-cohort detection threshold.
\item A synthetic benchmark with known ground truth. We release a simulator combining SNP generation with a latent-factor FC model (PSD-constrained, controlled heritability) for method auditing in the identifiable regime. Unlike real data, it provides full ground truth at every stage.
\item The Factor Reconstruction Head (FRH). A lightweight auxiliary loss that encourages the model away from a collapsed representation by predicting per-subject genetic factor scores or polygenic-score targets from the encoder's mean-pooled representation. On ADNI~\citep{weiner2013alzheimer}, the FRH produces $\Delta=+0.00379\pm0.00049$ ($R=11$, five seeds) using an auxiliary-loss weight selected independently from synthetic data.
\item The centred signal gap $\Delta$. A metric that exposes collapse-to-mean failures invisible to standard correlation metrics; baseline Transformers yield negative or non-significantly positive gaps on the real cohorts, while the FRH gives a positive gap on ADNI under the fixed selection protocol.
\end{enumerate}

In this paper, the FRH improves subject-specific FC prediction relative to the tested baselines, supported by the matched-target controls and permutation analyses. This framework provides a basis for evaluating stronger predictors as larger cohorts become available.

Well established GWAS approaches identify associated loci but is not a predictive framework \citep{international2009common,bulik2015ld,elliott2018genome}. Moreover, canonical correlation association and variants establish associations but are not designed for prediction and typically ignore PSD structure \citep{witten2009penalized,shu2020d}.  ComBat~\citep{johnson2007adjusting}, DeepComBat~\citep{hu2024deepcombat}, and domain-adversarial methods~\citep{ganin2016domain} reduce site-related variation, but may also suppress genetic signal when acquisition and genetic composition are mixed. Intermediate representation supervision is an established auxiliary training strategy~\citep{caruana1997multitask,vapnik2013nature}; the FRH instantiates it with biologically motivated targets rather than task-structural ones, most closely paralleling annotation supervision in protein structure prediction~\citep{senior2020improved}. Negative-result auditing and replication concerns in neuroimaging~\citep{wen2020convolutional,schulz2020different} motivate our synthetic benchmark and the $\Delta$ metric. 

Large-scale efforts to predict brain imaging-derived phenotypes (IDPs) from genetic data show that the majority of heritable IDPs can be significantly predicted by polygenic scores at biobank scale \citep{yang2024multi}, with FC traits reaching $R^2 \lesssim 5\%$ even at $N \sim 50{,}000$. Our work addresses the complementary structured prediction problem: rather than predicting scalar IDP summaries, we predict the full FC matrix, analyse the difficulty of genetic-weight estimation under an idealised model, and provide a centred evaluation tool for measuring subject-specific prediction. 

\section{Methods}
\label{sec:problem}

Consider a dataset of $N$ subjects with paired genetic and neuroimaging measurements. We index subjects by $n \in \{1, \ldots, N\}$ and SNP loci by $p \in \{1, \ldots, P\}$. For a subject $n$, we define $x(n) = (x_p(n))_{p=1}^P \in \{0, 1, 2\}^P$ as the SNP dosage vector where $x_p(n)$ counts the number of copies of the minor allele at locus $p$. We compute the allele-standardised version of
$x(n)$, $\tilde{x}(n) \in \mathbb{R}^P$ by normalising each SNP to zero mean and unit variance
across subjects. $Y(n) \in \mathcal{S}^R_+$ is the FC matrix, where $\mathcal{S}^R_+$ denotes the cone of $R \times R$ symmetric positive semidefinite  matrices. We write $X_{\mathrm{snp}} \in \{0,1,2\}^{N \times P}$ and $\tilde{X} \in \mathbb{R}^{N \times P}$ for the row-stacked genotype and standardized genotype matrices respectively. 

We study two cohorts: the Parkinson's Progression Markers Initiative (PPMI, $N_1=101$) and the Alzheimer's Disease Neuroimaging Initiative (ADNI, $N_2=184$). Both share the same preprocessing pipeline but differ in disease context, ancestry composition, and scanner hardware, giving rise to distribution shift that we formalise below.

\subsection{The Latent Factor Generative Model}
\label{sec:model_gen}

We model the SNP-to-FC relationship via $K$ latent genetic factors. In synthetic experiments, $K$ matches the number of factors used by the generator. For real cohorts, the Factor Reconstruction Head instead uses 10 polygenic-score targets as auxiliary supervision, to sufficiently factor for the variance explained in the FC data.

Let each of $k \in \{1, \ldots, K\}$ factors be a linear function of an individual's SNPs plus noise:
\begin{equation}
  z_k(n) = \gamma_k^\top \tilde{x}(n) + \delta_k(n)
  \label{eq:factor_gen}
\end{equation}

Here $\gamma_k$ is sparse with at most $s$ non-zero entries, $\delta_k$ is i.i.d.\ noise independent of the genotype. 

The proportion of $z_k$'s variance explained by the genetic term is the factor heritability $h^2_k$:

\begin{equation}
  \quad h^2_k = \frac{\mathrm{Var}(\gamma_k^\top \tilde{x})}{\mathrm{Var}(z_k)}.
\end{equation}


We write $z^{\mathrm{gen}}_k(n) = \gamma_k^\top \tilde{x}(n)$ for the genetic component of factor $k$ for subject $n$, and collect these into the matrix $Z_{\mathrm{gen}} \in \mathbb{R}^{N \times K}$ with $(n,k)$-entry $z^{\mathrm{gen}}_k(n)$.

\paragraph{Functional connectivity}
The FC matrix for subject $n$ is a sum of subject-specific rank-one components around a shared population mean:
\begin{equation}
  Y(n) = \sum_{k=1}^K z_k(n)^2 \, \lambda_k \lambda_k^\top
         + \psi I_R + E(n),
  \label{eq:fc_gen}
\end{equation}
where $\lambda_k$ is the $k$-th factor loading vector, $I_R$ denotes the $R\times R$ identity matrix and $E(n)$ is a symmetric noise matrix with entry-wise standard deviation $\sigma_E > 0$. Each signal term $\lambda_k\lambda_k^\top$ is positive semidefinite by construction. We collect the loading vectors into the matrix $\Lambda = [\lambda_1 \cdots \lambda_K] \in \mathbb{R}^{R \times K}$. The scalar $\psi > 0$ is the population-level baseline connectivity shared by all subjects, capturing non-genetic sources such as physiological noise and scanner floor effects. We set $\psi$ above the Wigner bound ($\psi > 2\sigma_E\sqrt{R}$, \citep{bai1993limit}) to favour positive definite $Y(n)$ under the random-noise approximation.

\paragraph{Distribution shift}
We distinguish two sources of between-cohort variation. \emph{Genetic shift} refers to differences in allele frequencies and linkage disequilibrium (LD) patterns due to ancestry composition; the effect sizes $\{\gamma_k\}$ and loadings $\Lambda$ are assumed shared across cohorts. \emph{Instrumental shift} refers to differences arising from scanner hardware and preprocessing pipelines, represented in our model by changes in the FC noise level $\sigma_E$ and baseline $\psi$. Although instrumental variation is not genetic in origin, the two sources may get mixed up when genetic composition and acquisition conditions are associated. Standard batch-correction methods such as ComBat~\citep{johnson2007adjusting} and domain-adversarial training aim to reduce cohort-related variation, but may also attenuate genetic signal under said ambiguity. The FRH (Section~\ref{sec:factor_head}) uses auxiliary genetic supervision to encourage retention of genotype-related information without explicitly disentangling these sources.

We measure subject-specific prediction quality using the \emph{centred signal gap} $\Delta = \bar{r}_c^{\mathrm{base}} - \bar{r}_c^{\mathrm{shuf}}$, where $\bar{r}_c$ is the mean per-subject Pearson correlation between predicted and true FC vectors after subtracting the fold-specific training-set mean FC from both, and the shuffle baseline uses permuted genetics. A positive $\Delta$ indicates that the model captures more subject-specific FC information from observed genetic inputs than from shuffled inputs. Statistical significance is assessed using permutation tests (Section~\ref{sec:statistical_testing}).

\subsection{The Collapse-to-Mean Failure Mode} 
\label{sec:factor_head}

We propose the Factor Reconstruction Head (FRH), a lightweight auxiliary module that mitigates collapse-to-mean. When added to a transformer trained on genetic features, it encourages the encoder to produce subject-specific representations rather than a shared population average. Let $X_{\mathrm{reg}}(n)$ denote the per-subject genetic feature matrix, where row $r$ contains the SNP-derived features assigned to brain region $r$ and $Y(n)$ the corresponding empirical functional connectivity (FC) matrix. Consider any model $f: X_\mathrm{reg} \to \hat{Y}$ trained to minimise reconstruction loss $\mathcal{L}_\mathrm{fc} = \|\hat{Y} - Y\|^2_F$. When the genetic features carry weak or no subject-specific signal, the loss is minimised by predicting the same matrix for every subject: $\hat{Y}(n) = \bar{Y}_{\mathrm{train}}$ for all $n$. This is the mean FC, and under squared loss it is always the optimal constant prediction. No architectural choice prevents this collapse; the training objective itself rewards it. When genetic features are uninformative about subject-level deviations, this constant predictor is the optimal solution under squared reconstruction loss.

Empirically, in section~\ref{sec:experiments} we see that the standard transformer achieves $\bar{r} \approx 0.69$ (PPMI) under raw subject-wise correlation, but centred $\bar{r}_c \approx -0.016$ --- the model correlates well with every subject because it predicts their shared mean, not their individual deviation. Shuffle controls confirm this: permuting genetics across subjects does not degrade performance because the features contribute noise rather than signal. 


\subsection{The Factor Reconstruction Head}
\label{sec:frh_design}

The input $X_{\mathrm{reg}}(n) \in \mathbb{R}^{R \times F}$ ($F=31$ cell-type features per region) is projected to $\mathbb{R}^{R \times D}$ and processed by a $4$-layer pre-norm transformer encoder with $8$ attention heads, producing contextualised node embeddings $H(n) \in \mathbb{R}^{R \times D}$. These are decoded to an FC prediction via a scaled outer product, $\hat{Y}(n) = \exp(s) \cdot H(n)H(n)^\top / \sqrt{D}$,
where $s \in \mathbb{R}$ is a learnable scalar; the outer product structure guarantees a PSD output without post-hoc projection.

To encourage the encoder to capture subject-specific information, we introduce a factor reconstruction head (FRH) that predicts each subject’s genetic factor scores from the learned representations. The FRH operationalizes this as a two-layer multilayer perceptron (MLP) applied to the mean-pooled encoder output.
\begin{equation}
  \hat{z}(n) =
\mathrm{MLP}\!\bigl(\mathrm{MeanPool}_r(H(n))\bigr)
  \in \mathbb{R}^{K_\mathrm{sup}},
  \label{eq:frh}
\end{equation}
where $H(n) \in \mathbb{R}^{R \times D}$ is the transformer's
contextualised node embedding for subject $n$ ($D$: hidden
dimension), and $K_{\mathrm{sup}}$ is the number of
supervision targets.
The MLP has architecture
$\mathrm{Linear}(D, D/2) \to \mathrm{GELU} \to
\mathrm{LayerNorm}(D/2) \to \mathrm{Linear}(D/2, K_\mathrm{sup})$. The FRH is trained using the following objective $\mathcal{L}_\mathrm{total}$:
\begin{equation}
\begin{aligned}
  \mathcal{L}_\mathrm{total} &=
    \mathcal{L}_\mathrm{fc}
    + \lambda_\mathrm{factor} \cdot \mathcal{L}_\mathrm{factor}, \\
  \mathcal{L}_\mathrm{factor} &=
    \frac{1}{N}\sum_{n=1}^N
      \|\hat{z}(n) - z_\mathrm{target}(n)\|^2,
\end{aligned}
  \label{eq:frh_loss}
\end{equation}
where $z_\mathrm{target}(n) \in \mathbb{R}^{K_\mathrm{sup}}$ is a per-subject supervision target with meaningful between-subject variance.

A model with collapsed encoder representations will produce nearly identical pooled features: $\mathrm{MeanPool}_r(H(n)) \approx c$ for all $n$. Since the supervision targets $z_{\mathrm{target}}(n)$ vary across subjects, such a model is predicting a constant against a varying target and therefore incurs $\mathcal{L}_{\mathrm{factor}} \geq \mathrm{Var}_n(z_{\mathrm{target}})$ regardless of how well it fits mean FC. When the targets have sufficient between-subject variance, this penalty encourages the encoder away from a subject-invariant representation.

Two properties of the supervision target are jointly required. First, it must have non-negligible between-subject variance ($\mathrm{std}_n(z_\mathrm{target}) > 0.1$ per dimension, verified before applying the FRH; check included in released code). Second, that variance should be correlated with the true genetic factors $Z_\mathrm{gen}$, quantified by the proxy quality $\rho^2 = \mathrm{Corr}^2(z_\mathrm{target}, Z_\mathrm{gen})$. We discuss these requirements and their empirical values in Section~\ref{sec:targets}.

Under shuffle control, the factor loss penalises the model for predicting subject $n$'s genetic factors from subject $\pi(n)$'s features. The shuffle model therefore cannot converge on $\mathcal{L}_\mathrm{factor}$, producing systematically higher validation loss than the baseline model. This val loss divergence is observed in synthetic and real data (Sections~\ref{sec:exp_synthetic} and~\ref{sec:exp_real}); the matched random-target control provides more direct evidence of the importance of genetically informative supervision for FC prediction.

\subsection{Supervision Targets and Proxy Quality}
\label{sec:targets}

\paragraph{Oracle targets (synthetic data only).}
On synthetic data we use $z_{\mathrm{target}}(n) = z^{\mathrm{gen}}(n), \quad n = 1, \ldots, N$. This establishes an upper bound on FRH performance, with $\rho^2 = 1$ by construction.

\textbf{Polygenic score targets (real data).}
On real data we use polygenic scores (PRS) computed with PRSice-2 \citep{choi2019prsice} from brain connectivity GWAS summary statistics \citep{elliott2018genome}, providing $K_\mathrm{sup}=10$ biologically grounded targets with moderate between-subject variance (std\,$\approx$\,0.8--1.2 after standardisation). As an exploratory measure of PRS--FC association, we compute the maximum squared Pearson correlation between PRS scores and leading principal components (PCs) of mean-centred FC variation (the Supplementary Material), obtaining $\hat\rho^2 \approx 0.17$ (ADNI) and $\hat\rho^2 \approx 0.08$ (PPMI).

These full-cohort PRS--FC associations are not direct estimates of correlation with the unobserved genetic factors; they indicate scope for improving target construction.

\textbf{Feature mean proxy (real data, no external GWAS).}
SNPEnSe \citep{raudvere2019g} encodes SNPs into cell-type feature vectors by aggregating variant effects across tissue-specific regulatory annotations. Despite encoding biologically meaningful information, these features have near-zero between-subject variance (pairwise correlation $\approx -0.01$), making them unsuitable as FRH supervision targets. The proxy is essentially constant across subjects and contributes no useful signal to the factor loss.

\textbf{Theoretical Connection}

The FRH is motivated by the oracle regression problem in Stage~B (Section~\ref{sec:stage_b}): informative auxiliary targets may help retain genetic variation in the encoder. Higher target quality offers a clear axis for future improvement, although the conditional sparse-recovery result does not establish a sample-complexity guarantee for the FRH.

\section{Finite-Sample Recovery Analysis}
\label{sec:identifiability}

In this section, we examine the sample requirements for recovering genetic weights under a sparse latent-factor model. The analysis proceeds in two stages. Stage A estimates the latent factors $Z$ from the FC observations $\{Y(n)\}$. Stage B recovers the genetic weight matrix $\Gamma = [\gamma_1 \cdots \gamma_K]$ from the standardised SNP matrix $\tilde{X}$ and the factor responses $Z$. Our formal result concerns Stage B, assuming factor responses are observed. We work under standard sparse recovery assumptions (RE condition on $\tilde{X}$, bounded noise, sparse genetic effects; Section A of the Supplementary Material).  

\paragraph{Stage A: factors from FC.} Stage A concerns recovering $\Lambda$ and $Z$ from the FC observations $\{Y(n)\}$ via factor model estimation. Standard factor models admit recovery guarantees under conditions on the factor structure and signal-to-noise ratio~\citep{bai2003inferential}. In our generator, FC depends on $z_k^2$, so the signs of the factors are not identified without additional assumptions. We therefore analyse Stage B conditional on observed factor responses.

\subsection{Stage B: Genetic Weights from SNP Data}
\label{sec:stage_b}

The Lasso estimator applied to the sparse regression $z_k=\tilde{X}\gamma_k+\delta_k$ gives a finite-sample estimation bound, conditional on observed factor responses.

\begin{theorem}[Conditional genetic-weight estimation]
\label{thm:main}
Under Assumptions 2--3 (Supplementary Material), fit a separate Lasso regression to each observed factor response $z_k=\tilde{X}\gamma_k+\delta_k$, using penalty
\begin{equation}
  \mu=2M\sqrt{\frac{2\log(2PK/\alpha)}{N}},
\end{equation}
where $0<\alpha<1$, $M$ bounds the factor noise, and $\kappa>0$ is the restricted eigenvalue constant of $\tilde{X}$. Then, simultaneously for all $k\in[K]$, with probability at least $1-\alpha$,
\begin{equation}
  \|\hat\gamma_k-\gamma_k\|_2\leq\frac{3\mu\sqrt{s}}{\kappa^2}.
  \label{eq:main_condition}
\end{equation}
For fixed $M$ and $\kappa$ bounded away from zero, the estimation error vanishes when $s\log(PK)/N\to0$.
\end{theorem}

The proof is provided in the Supplementary Material. The result characterises the sample requirements for genetic-weight estimation in an idealised case where the factor responses are already known. Estimating them from FC introduces additional uncertainty.

\paragraph{Heritability calibration.} At $N=600$, $K=5$, $s=50$, $P=5{,}000$, an illustrative reference near $h^2\approx0.08$ was calibrated against the synthetic benchmark (the Supplementary Material). The value is generator-specific rather than a threshold derived from Theorem~\ref{thm:main}. Published FC heritability estimates ($h^2=0.05$--$0.20$, \citep{ge2017heritability}) motivate studying the low-signal regime. The centred signal gap $\Delta$ provides an empirical measure of subject-specific prediction beyond the shared population FC structure.

\section{Experiments}
\label{sec:experiments}

\paragraph{Datasets.}
We use two independent cohorts (Table~\ref{tab:datasets}) and construct genetic feature representations corresponding to the 31 superclusters from TDEP \citep{siletti2023transcriptomic}. \textit{PPMI} ($N=101$; 86 PD, 15 HC) uses a targeted PD-locus SNP panel (1,212 post-quality control SNPs; 432 mapping to TDEP genes, 35.6\% coverage) \citep{marek2018parkinson,siletti2023transcriptomic}. \textit{ADNI} ($N=184$; Alzheimer's Disease-AD/Mild Cognitive Impairment-MCI/Cognitively Normal-CN) uses a genome-wide Illumina array (238,769 post-QC SNPs; 161,150 mapping to TDEP genes, 67.5\% coverage) \citep{weiner2013alzheimer}. Both cohorts were preprocessed with an identical imaging pipeline and parcellated using the AAL116 atlas \citep{tzourio2002automated}, aggregated to 11 macro-regions for primary experiments and evaluated at full 116-region resolution for robustness. Following genotype quality control, SNPs are mapped to genes and the 31 TDEP superclusters to construct an $R\times31$ genetic feature matrix per subject. Separately, PRSice-2 constructs ten standardised supervision targets from external brain-connectivity GWAS summary statistics; these are used only during training. 

\begin{table}[h]
\centering
\caption{Dataset summary.}
\label{tab:datasets}
\small
\setlength{\tabcolsep}{4pt}
\resizebox{\columnwidth}{!}{%
\begin{tabular}{lcclccc}
\toprule
Dataset & Disease & $N$ & Genotyping & SNPs & TDEP cov. & Resolution \\
\midrule
PPMI & Parkinson's & 101 & Targeted PD-loci & 1{,}212 & 35.6\% & 11 / 116 \\
ADNI & Alzheimer's & 184 & Genome-wide & 238{,}769 & 67.5\% & 11\,/\,116 \\
\bottomrule
\end{tabular}
}
\end{table}

\paragraph{Evaluation protocol.}
Primary metric: centred signal gap $\Delta = \bar{r}_c^\mathrm{base} - \bar{r}_c^\mathrm{shuf}$ where $\bar{r}_c$ is mean per-subject Pearson correlation after subtracting the fold-specific training-set mean FC. A positive $\Delta$ favours the observed genetic pairing over the shuffled-input control. All results use 5-fold cross-validation, with five seeds varying initialisation and fold assignment. The primary endpoint is ADNI at $R=11$ regions, with $\lambda_{\mathrm{factor}}=0.01547$ selected from synthetic data alone before evaluating ADNI. The original ADNI $\lambda$-sweep is retained as an exploratory single-seed analysis. \emph{Baselines} comprise (1) ridge regression on PCA-reduced SNP features; (2) the standard Transformer ($\lambda=0$); (3) FRH and its exploratory $\lambda$-sweep; and (4) additional MLP, matched-random-target, and two-stage low-rank controls at the fixed weight. Statistical inference is described in Section~\ref{sec:statistical_testing}.

\subsection{Statistical Testing}
\label{sec:statistical_testing}

We report variation across five seeds separately from subject-level statistical inference. For the primary ADNI endpoint, an evaluation-level permutation test ($B=9{,}999$) reassigns the fitted model's predicted FC matrices across subjects and compares the observed centred correlation with this pairing null; it is conditional on the trained model and is not a direct test of the two-arm difference $\Delta$. A separate full-pipeline permutation test reassigns genetics relative to FC, retrains the five-fold models, and evaluates $\Delta$ across $B=50$ permutations. Its minimum attainable $p$-value is $1/51$. Seed-based $t$-tests in the earlier $\lambda=0.10$ analysis describe variation in training and splits rather than population-level uncertainty. ADNI at $R=116$, PPMI, and the parameter sweeps are secondary or exploratory analyses.

\subsection{Synthetic Benchmark}
\label{sec:exp_synthetic}

Since real-world data for this task is sparse, we introduce a reusable synthetic benchmark for evaluating genetic FC prediction methods under known ground truth. The benchmark answers three specific questions that real data is not able to: (1) does a method recover signal when signal provably exists at a specified strength? (2) does the evaluation protocol control false positives under the null? (3) does a proposed architectural modification improve signal detection at the signal-to-noise ratio (SNR) regime relevant to real data? We make no claim that the benchmark is biologically realistic; its purpose is to audit method and protocol behaviour under controlled conditions. The generator uses \texttt{msprime} coalescent SNP simulation \citep{kelleher2016efficient} with $P=5{,}000$ SNPs, $K=5$ latent factors, PSD-guaranteed FC (Wigner bound on $\psi$), and a two-stage noisy annotation adapter.

We validate 17 independent statistical properties across 80 settings (4 heritabilities $\times$ 2 sample sizes $\times$ 10 seeds); all pass. At SNR\,=\,1.6 ($h^2=0.40$, $\sigma_E=0.05$) --- a controlled weak-signal setting --- the standard transformer achieves $\Delta \approx 0$ (indistinguishable from null), while the FRH achieves $\Delta = 0.011 \pm 0.003$ (Table~\ref{tab:synthetic}). At high SNR (SNR\,=\,4.0) both architectures detect signal; the standard transformer holds a slight advantage because oracle factor supervision introduces a mild trade-off against direct FC reconstruction when signal is already strong.

At SNR\,=\,1.6 the FRH shuffle model cannot converge (val loss $9.3 \pm 0.5$) because the factor head is penalised for predicting $Z_\mathrm{gen}$ from mismatched shuffled features; the FRH baseline converges cleanly ($2.8 \pm 0.2$), ratio $3.3\times$. The standard transformer shows no analogous gap ($6.9 \pm 1.0$ vs $6.6 \pm 0.9$), showing that the auxiliary target is learned in the matched-input arm. The loss divergence alone does not establish FC-specific information.

\begin{table}[t]
\centering
\caption{
  Synthetic benchmark ($N=600$). $\bar{r}_c$ and $\Delta$ in units of $10^{-3}$, mean\,$\pm$\,std over 5 seeds.
}
\label{tab:synthetic}
\vspace{4pt}
\small
\setlength{\tabcolsep}{4pt}
\begin{tabular}{ccc|cc|cc}
\toprule
& & &
  \multicolumn{2}{c|}{\textbf{Std.\ Transformer}} &
  \multicolumn{2}{c}{\textbf{FRH} ($\lambda=0.1$)} \\
$h^2$ & $\sigma_E$ & SNR &
  $\bar{r}_c$ & $\Delta$ &
  $\bar{r}_c$ & $\Delta$ \\
\midrule
0.00 & 0.10 & --- &
  $6\pm3$ & $0\pm2$ &
  $6\pm4$ & $-1\pm3$ \\
0.20 & 0.05 & 1.6 &
  $24\pm4$ & $0\pm3$ &
  $43\pm6$ & $6\pm3$ \\
0.40 & 0.05 & 1.6 &
  $45\pm5$ & $0\pm4$ &
  $48\pm5$ & $11\pm3$ \\
0.60 & 0.05 & 1.6 &
  $46\pm6$ & $2\pm4$ &
  $55\pm6$ & $13\pm4$ \\
0.60 & 0.02 & 4.0 &
  $124\pm9$ & $42\pm8$ &
  $113\pm10$ & $35\pm6$ \\
\bottomrule
\end{tabular}
\end{table}

\begin{figure}[t]
\centering
\includegraphics[width=\linewidth]{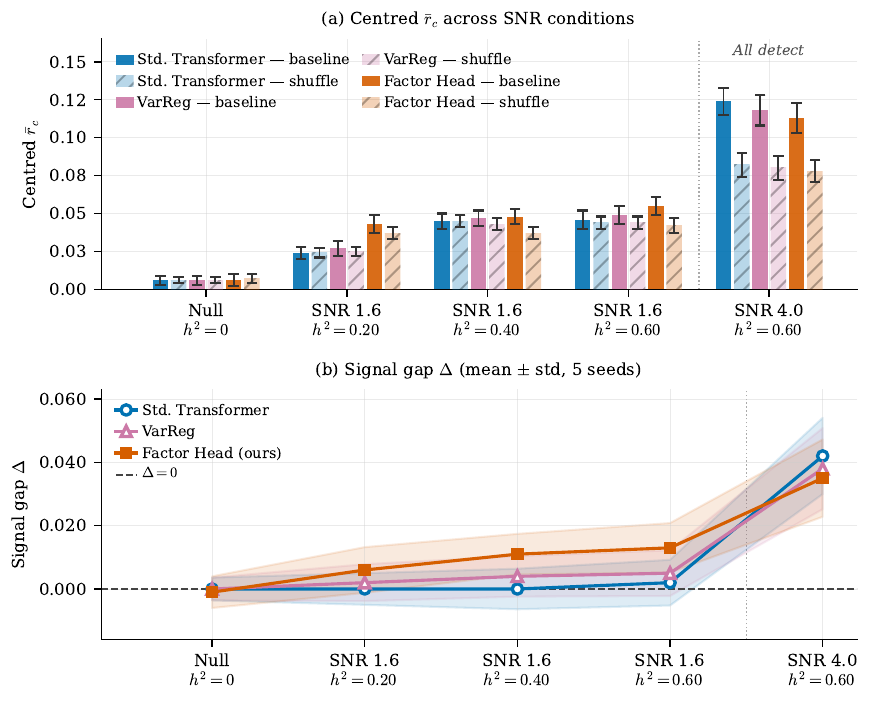}
\caption{Synthetic benchmark recovery curve. (a) Centred $\bar{r}_c$ for baseline and shuffle control across five SNR conditions (mean\,$\pm$\,std, 5 seeds). (b) Signal gap $\Delta = \bar{r}_c^\mathrm{base} - \bar{r}_c^\mathrm{shuf}$. Yellow shading marks the regime where the standard transformer fails ($\Delta\approx0$); the FRH yields positive gaps in the non-null weak-signal settings.
}
\label{fig:recovery_curve}
\end{figure}

\subsection{Real Cohort Experiments}
\label{sec:exp_real}

\paragraph{Baseline results confirm the null regime.}
Ridge achieves $R^2 < 0$ for 100\% of FC edges on both cohorts at all PCA dimensionalities tested. The standard Transformer produces $\Delta < 0$ for both cohorts at $R=11$; its small positive $\Delta$ on ADNI at $R=116$ is not significant (Table~\ref{tab:real_baselines}).

\paragraph{Exploratory factor head $\lambda$-sweep on ADNI.}
The standard transformer ($\lambda=0$) produces $\Delta = -0.023$, replicating collapse-to-mean. As $\lambda$ increases, $\Delta$ crosses zero between $\lambda=0.01$ and $\lambda=0.05$, peaks at $\lambda=0.10$ with $\Delta = +0.005$ (single seed), and degrades for $\lambda > 0.5$. The val loss gap grows monotonically from approximately equal at $\lambda=0$ (5.47 vs 5.52) to 4.44 vs 7.83 at $\lambda=0.10$ (Table~\ref{tab:lambda_sweep}). This divergence confirms that the auxiliary objective distinguishes matched and shuffled genetic inputs, but does not by itself establish improved FC prediction.

\paragraph{PPMI replication.}
At $\lambda=0.10$ on PPMI: $\Delta=+0.002\pm0.004$, seed-level one-sided $p=0.16$ (3/5 seeds positive); this does not establish significant replication. The val loss gap (4.21 vs 5.89) shows that the auxiliary objective distinguishes observed and shuffled inputs. We note a potential confound specific to PPMI: 29.7\% of the targeted SNP panel maps to chromosome 4 in the SNCA locus, and the PRS targets are derived from brain connectivity GWAS that may partially capture SNCA-pathway effects. This creates a risk of spurious correlation between PRS targets and disease status (PD vs HC), rather than FC variation per se. The $\Delta$ results on PPMI should therefore be interpreted cautiously until replicated in a healthy population cohort; we flag this as a limitation in Section~\ref{sec:analysis}.

\begin{table}[t]
\centering
\caption{
  Baseline performance results on real cohorts. $\bar{r}_c$ and $\Delta$ reported in units of $10^{-3}$. All $\Delta \leq 0$ or not significantly positive. Val loss columns give baseline (B) and shuffle (S) means separately.
}
\label{tab:real_baselines}
\vspace{4pt}
\small
\setlength{\tabcolsep}{4pt}
\resizebox{\columnwidth}{!}{%
\begin{tabular}{llccc cc}
\toprule
\textbf{Dataset} & \textbf{Model} &
  $\bar{r}_c^{\,\mathrm{base}}$ & $\bar{r}_c^{\,\mathrm{shuf}}$ &
  $\Delta$ & $\mathcal{L}_B$ & $\mathcal{L}_S$ \\
\midrule
PPMI, $R=11$  & Std.\ Transformer &
  $-16\pm13$ & $-10\pm16$ & $-6$ & 4.78 & 4.92 \\
PPMI, $R=116$ & Std.\ Transformer &
  $-8\pm14$ & $-5\pm20$ & $-3$ & 131.4 & 135.2 \\
ADNI, $R=11$  & Std.\ Transformer &
  $-37\pm24$ & $-16\pm12$ & $-21$ & 6.09 & 4.51 \\
ADNI, $R=116$ & Std.\ Transformer &
  $-16\pm12$ & $-19\pm9$ &  $+3$ & 153.7 & 157.6 \\
\bottomrule
\end{tabular}
}
\end{table}

\begin{table}[t]
\centering
\caption{FRH results on real cohorts: $\Delta$ (mean$\pm$std over five seeds). ADNI at $R=11$ with $\lambda=0.01547$ is the primary endpoint. Evaluation-level permutation $p$-values test the fitted baseline predictor's centred correlation, not $\Delta$ directly. Original $\lambda=0.10$ results are retained for comparison.}
\label{tab:real_frh}
\vspace{4pt}
\small
\resizebox{\columnwidth}{!}{%
\begin{tabular}{llccc}
\toprule
\textbf{Dataset} & $\lambda$ & $\Delta$ & Seeds $>0$ & Eval. perm. $p$ \\
\midrule
ADNI, $R=11$ & 0.01547 & $+0.00379\pm0.00049$ & 5/5 & 0.0088 \\
ADNI, $R=116$ & 0.01547 & $+0.01647\pm0.00372$ & 5/5 & 0.0146 \\
PPMI, $R=11$ & 0.10 & $+0.002\pm0.004$ & 3/5 & --- \\
\midrule
ADNI, $R=11$ & 0.10 & $+0.004\pm0.002$ & 5/5 & --- \\
ADNI, $R=116$ & 0.10 & $+0.015\pm0.013$ & 4/5 & --- \\
\bottomrule
\end{tabular}
}
\end{table}

\begin{table}[t]
\centering
\caption{Additional baselines on the primary ADNI endpoint ($R=11$; five seeds). Entries are $\Delta$ (mean$\pm$std), except ridge ($R^2$). The auxiliary-head models use $\lambda=0.01547$.}
\label{tab:additional_baselines}
\vspace{4pt}
\small
\resizebox{\columnwidth}{!}{%
\begin{tabular}{lc}
\toprule
\textbf{Model} & Result \\
\midrule
Ridge on PCA-reduced SNPs & $R^2<0$ (all edges) \\
Standard Transformer ($\lambda=0$) & $-0.017\pm0.009$ \\
MLP with the same auxiliary head & $-0.02101\pm0.0096$ \\
Transformer + matched-variance random targets & $-0.0091\pm0.0012$ \\
Two-stage low-rank regression & $-0.241\pm0.014$ \\
Transformer + FRH (PRS targets) & $+0.00379\pm0.00049$ \\
\bottomrule
\end{tabular}
}
\end{table}

\begin{table}[t]
\centering
\caption{
  Factor head $\lambda$-sweep on ADNI ($R=11$, single seed).
  Val loss: baseline / shuffle mean.
}
\label{tab:lambda_sweep}
\vspace{4pt}
\small
\resizebox{\columnwidth}{!}{%
\begin{tabular}{lccccc}
\toprule
$\lambda$ &
  $\bar{r}_c^\mathrm{base}$ & $\bar{r}_c^\mathrm{shuf}$ &
  $\Delta$ & Val loss (B / S) & Ratio \\
\midrule
0.00 & $-0.018$ & $+0.005$ & $-0.023$ & 5.47 / 5.52 & $1.01\times$ \\
0.01 & $-0.003$ & $+0.004$ & $-0.007$ & 4.79 / 5.90 & $1.23\times$ \\
0.05 & $+0.003$ & $+0.002$ & $+0.001$ & 4.53 / 6.69 & $1.48\times$ \\
0.10 & $+0.005$ & $+0.001$ & $+0.005$ & 4.44 / 7.83 & $1.76\times$ \\
0.50 & $+0.003$ & $+0.002$ & $+0.001$ & 5.31 / 9.93 & $1.87\times$ \\
1.00 & $-0.008$ & $-0.001$ & $-0.007$ & 6.69 / 11.79 & $1.76\times$ \\
\bottomrule
\end{tabular}
}
\end{table}

\begin{figure}[t]
\centering
\includegraphics[width=\linewidth]{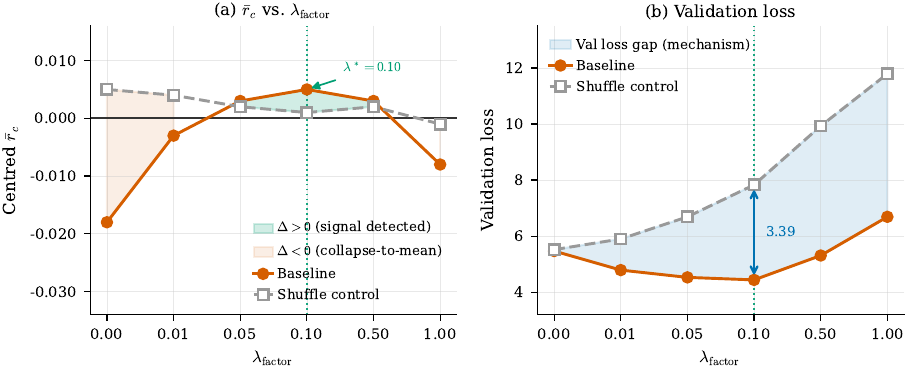}
\caption{Factor head $\lambda$-sweep on ADNI ($N=184$, $R=11$).
  (a) Centred $\bar{r}_c$ for baseline and shuffle control.
  (b) Validation loss for baseline and shuffle.
  The single-seed sweep is exploratory; validation-loss divergence may reflect learning the genetics-to-PRS task independently of FC prediction.
}
\label{fig:lambda_sweep}
\end{figure}
                                                             
\paragraph{Multi-seed validation.}
At the fixed $\lambda=0.01547$ on ADNI ($R=11$), the FRH produces $\Delta=+0.00379\pm0.00049$ in 5/5 seeds. The centred baseline and shuffle correlations are $+0.00479$ and $+0.00100$, respectively: the gap reflects an improvement in the matched-input arm rather than deterioration of the shuffled arm. The evaluation-level permutation test gives $p=0.0088$, and the full-pipeline test with retraining across 50 permutations gives $p=0.0196$ (none exceeded the observed $\Delta$). The matched-random-target and MLP controls do not reproduce the improvement (Table~\ref{tab:additional_baselines}).

\paragraph{High-resolution parcellation.}
At $R=116$ (6,670 off-diagonal FC edges), the FRH produces $\Delta=+0.01647\pm0.00372$ at the pre-specified $\lambda$, with 5/5 seeds positive. Its centred baseline and shuffle correlations are $+0.02368$ and $+0.00721$, and the evaluation-level permutation test gives $p=0.0146$ (exploratory). The standard Transformer gives a small, non-significantly positive $\Delta$ at this resolution. An exploratory network-level decomposition gives mean centred correlations of 0.018 in the default mode and 0.015 in the frontoparietal network; neither survives correction for multiple comparisons.

\section{Analysis and Discussion}
\label{sec:analysis}

The finite-sample analysis characterises the sample requirements for sparse genetic-weight estimation under observed latent factors. A synthetic calibration near $h^2\approx0.08$ at $N=600$ provides a reference for the weak-signal regime rather than a theoretical detection boundary. The synthetic recovery curve shows the FRH detecting signal at SNR\,=\,1.6 where the standard Transformer fails. On real data, the FRH produces a positive $\Delta$ on ADNI under an auxiliary-loss weight chosen independently from synthetic data. The effect persists over five seeds and is not reproduced by the additional MLP, low-rank, or random-target controls. Together, the theory, synthetic experiments, and real-data findings illustrate the difficulty of recovering subject-specific genetic contributions to FC at current cohort sizes.

Standard Transformers trained on genetic features tend towards population-mean FC prediction in our experiments. Evidence: (1) $\Delta < 0$ on both real cohorts at $R=11$; (2) baseline val loss $\approx$ shuffle val loss at $\lambda=0$; (3) raw $\bar{r} \approx 0.69$ (PPMI) while centred $\bar{r}_c \approx -0.016$; (4) on ADNI, shuffle raw correlation exceeds baseline. This failure is invisible under uncentred metrics. We recommend reporting the centred signal gap $\Delta$ alongside raw FC correlation when evaluating subject-specific genetic FC prediction.

\paragraph{Limitations.} The small sample sizes ($N=184$ for ADNI, $N=101$ for PPMI) limit generality, and the positive ADNI result is not significantly replicated on PPMI. \textit{PRS target quality.} The observed PRS--FC PC association ($\hat\rho^2 \approx 0.17$ on ADNI) suggests room for improving auxiliary supervision; genetically predicted gene expression or PRS from larger FC-specific GWAS are natural next steps. The PPMI cohort carries a SNCA-pathway confound (Section~\ref{sec:exp_real}); generality to healthy populations remains to be established. The sparse-recovery analysis assumes observed factor responses and an idealised latent-factor model; the true biological mechanism is more complex.

\bibliographystyle{IEEEtranN}
\bibliography{references}

\begin{thebibliography}{32}
\providecommand{\natexlab}[1]{#1}
\providecommand{\url}[1]{#1}
\csname url@samestyle\endcsname
\providecommand{\newblock}{\relax}
\providecommand{\bibinfo}[2]{#2}
\providecommand{\BIBentrySTDinterwordspacing}{\spaceskip=0pt\relax}
\providecommand{\BIBentryALTinterwordstretchfactor}{4}
\providecommand{\BIBentryALTinterwordspacing}{\spaceskip=\fontdimen2\font plus
\BIBentryALTinterwordstretchfactor\fontdimen3\font minus
  \fontdimen4\font\relax}
\providecommand{\BIBforeignlanguage}[2]{{%
\expandafter\ifx\csname l@#1\endcsname\relax
\typeout{** WARNING: IEEEtranN.bst: No hyphenation pattern has been}%
\typeout{** loaded for the language `#1'. Using the pattern for}%
\typeout{** the default language instead.}%
\else
\language=\csname l@#1\endcsname
\fi
#2}}
\providecommand{\BIBdecl}{\relax}
\BIBdecl

\bibitem[Ge et~al.(2017)Ge, Holmes, Buckner, Smoller, and
  Sabuncu]{ge2017heritability}
T.~Ge, A.~J. Holmes, R.~L. Buckner, J.~W. Smoller, and M.~R. Sabuncu,
  ``Heritability analysis with repeat measurements and its application to
  resting-state functional connectivity,'' \emph{Proceedings of the National
  Academy of Sciences}, vol. 114, no.~21, pp. 5521--5526, 2017.

\bibitem[Colclough et~al.(2017)Colclough, Smith, Nichols, Winkler,
  Sotiropoulos, Glasser, Van~Essen, and Woolrich]{colclough2017heritability}
G.~L. Colclough, S.~M. Smith, T.~E. Nichols, A.~M. Winkler, S.~N. Sotiropoulos,
  M.~F. Glasser, D.~C. Van~Essen, and M.~W. Woolrich, ``The heritability of
  multi-modal connectivity in human brain activity,'' \emph{elife}, vol.~6, p.
  e20178, 2017.

\bibitem[Tissink et~al.(2023)Tissink, Werme, de~Lange, Savage, Wei, de~Leeuw,
  Nagel, Posthuma, and van~den Heuvel]{tissink2023genetic}
E.~Tissink, J.~Werme, S.~C. de~Lange, J.~E. Savage, Y.~Wei, C.~A. de~Leeuw,
  M.~Nagel, D.~Posthuma, and M.~P. van~den Heuvel, ``The genetic architectures
  of functional and structural connectivity properties within cerebral
  resting-state networks,'' \emph{eneuro}, vol.~10, no.~4, 2023.

\bibitem[Shen et~al.(2017)Shen, Finn, Scheinost, Rosenberg, Chun, Papademetris,
  and Constable]{shen2017using}
X.~Shen, E.~S. Finn, D.~Scheinost, M.~D. Rosenberg, M.~M. Chun,
  X.~Papademetris, and R.~T. Constable, ``Using connectome-based predictive
  modeling to predict individual behavior from brain connectivity,''
  \emph{nature protocols}, vol.~12, no.~3, pp. 506--518, 2017.

\bibitem[Li et~al.(2021)Li, Zhou, Dvornek, Zhang, Gao, Zhuang, Scheinost,
  Staib, Ventola, and Duncan]{li2021braingnn}
X.~Li, Y.~Zhou, N.~Dvornek, M.~Zhang, S.~Gao, J.~Zhuang, D.~Scheinost, L.~H.
  Staib, P.~Ventola, and J.~S. Duncan, ``Braingnn: Interpretable brain graph
  neural network for fmri analysis,'' \emph{Medical image analysis}, vol.~74,
  p. 102233, 2021.

\bibitem[Kan et~al.(2022)Kan, Dai, Cui, Zhang, Guo, and Yang]{kan2022brain}
X.~Kan, W.~Dai, H.~Cui, Z.~Zhang, Y.~Guo, and C.~Yang, ``Brain network
  transformer,'' \emph{Advances in Neural Information Processing Systems},
  vol.~35, pp. 25\,586--25\,599, 2022.

\bibitem[Kim et~al.(2023)Kim, Kwon, Joo, Bae, Lee, Jung, Yoo, Cha, and
  Moon]{kim2023swift}
P.~Kim, J.~Kwon, S.~Joo, S.~Bae, D.~Lee, Y.~Jung, S.~Yoo, J.~Cha, and T.~Moon,
  ``Swift: Swin 4d fmri transformer,'' \emph{Advances in Neural Information
  Processing Systems}, vol.~36, pp. 42\,015--42\,037, 2023.

\bibitem[Caro et~al.(2023)Caro, Fonseca, Averill, Rizvi, Rosati, Cross, Mittal,
  Zappala, Levine, Dhodapkar, et~al.]{caro2023brainlm}
J.~O. Caro, A.~H. d.~O. Fonseca, C.~Averill, S.~A. Rizvi, M.~Rosati, J.~L.
  Cross, P.~Mittal, E.~Zappala, D.~Levine, R.~M. Dhodapkar \emph{et~al.},
  ``Brainlm: A foundation model for brain activity recordings,''
  \emph{BioRxiv}, pp. 2023--09, 2023.

\bibitem[Consortium et~al.(2009)]{international2009common}
I.~S. Consortium \emph{et~al.}, ``Common polygenic variation contributes to
  risk of schizophrenia that overlaps with bipolar disorder,'' \emph{Nature},
  vol. 460, no. 7256, p. 748, 2009.

\bibitem[Bulik-Sullivan et~al.(2015)Bulik-Sullivan, Loh, Finucane, Ripke, Yang,
  Patterson, Daly, Price, and Neale]{bulik2015ld}
B.~K. Bulik-Sullivan, P.-R. Loh, H.~K. Finucane, S.~Ripke, J.~Yang,
  N.~Patterson, M.~J. Daly, A.~L. Price, and B.~M. Neale, ``Ld score regression
  distinguishes confounding from polygenicity in genome-wide association
  studies,'' \emph{Nature genetics}, vol.~47, no.~3, pp. 291--295, 2015.

\bibitem[Weiner et~al.(2013)Weiner, Veitch, Aisen, Beckett, Cairns, Green,
  Harvey, Jack, Jagust, Liu, et~al.]{weiner2013alzheimer}
M.~W. Weiner, D.~P. Veitch, P.~S. Aisen, L.~A. Beckett, N.~J. Cairns, R.~C.
  Green, D.~Harvey, C.~R. Jack, W.~Jagust, E.~Liu \emph{et~al.}, ``The
  alzheimer's disease neuroimaging initiative: a review of papers published
  since its inception,'' \emph{Alzheimer's \& Dementia}, vol.~9, no.~5, pp.
  e111--e194, 2013.

\bibitem[Elliott et~al.(2018)Elliott, Sharp, Alfaro-Almagro, Shi, Miller,
  Douaud, Marchini, and Smith]{elliott2018genome}
L.~T. Elliott, K.~Sharp, F.~Alfaro-Almagro, S.~Shi, K.~L. Miller, G.~Douaud,
  J.~Marchini, and S.~M. Smith, ``Genome-wide association studies of brain
  imaging phenotypes in uk biobank,'' \emph{Nature}, vol. 562, no. 7726, pp.
  210--216, 2018.

\bibitem[Witten et~al.(2009)Witten, Tibshirani, and
  Hastie]{witten2009penalized}
D.~M. Witten, R.~Tibshirani, and T.~Hastie, ``A penalized matrix decomposition,
  with applications to sparse principal components and canonical correlation
  analysis,'' \emph{Biostatistics}, vol.~10, no.~3, pp. 515--534, 2009.

\bibitem[Shu et~al.(2020)Shu, Wang, and Zhu]{shu2020d}
H.~Shu, X.~Wang, and H.~Zhu, ``D-cca: A decomposition-based canonical
  correlation analysis for high-dimensional datasets,'' \emph{Journal of the
  American Statistical Association}, vol. 115, no. 529, pp. 292--306, 2020.

\bibitem[Johnson et~al.(2007)Johnson, Li, and Rabinovic]{johnson2007adjusting}
W.~E. Johnson, C.~Li, and A.~Rabinovic, ``Adjusting batch effects in microarray
  expression data using empirical bayes methods,'' \emph{Biostatistics},
  vol.~8, no.~1, pp. 118--127, 2007.

\bibitem[Hu et~al.(2024)Hu, Lucas, Chen, Coleman, Horng, Ng, Tustison, Davis,
  Shou, Li, et~al.]{hu2024deepcombat}
F.~Hu, A.~Lucas, A.~A. Chen, K.~Coleman, H.~Horng, R.~W. Ng, N.~J. Tustison,
  K.~A. Davis, H.~Shou, M.~Li \emph{et~al.}, ``Deepcombat: A statistically
  motivated, hyperparameter-robust, deep learning approach to harmonization of
  neuroimaging data,'' \emph{Human brain mapping}, vol.~45, no.~11, p. e26708,
  2024.

\bibitem[Ganin et~al.(2016)Ganin, Ustinova, Ajakan, Germain, Larochelle,
  Laviolette, March, and Lempitsky]{ganin2016domain}
Y.~Ganin, E.~Ustinova, H.~Ajakan, P.~Germain, H.~Larochelle, F.~Laviolette,
  M.~March, and V.~Lempitsky, ``Domain-adversarial training of neural
  networks,'' \emph{Journal of machine learning research}, vol.~17, no.~59, pp.
  1--35, 2016.

\bibitem[Caruana(1997)]{caruana1997multitask}
R.~Caruana, ``Multitask learning,'' \emph{Machine learning}, vol.~28, no.~1,
  pp. 41--75, 1997.

\bibitem[Vapnik(2013)]{vapnik2013nature}
V.~Vapnik, \emph{The nature of statistical learning theory}.\hskip 1em plus
  0.5em minus 0.4em\relax Springer science \& business media, 2013.

\bibitem[Senior et~al.(2020)Senior, Evans, Jumper, Kirkpatrick, Sifre, Green,
  Qin, {\v{Z}}{\'\i}dek, Nelson, Bridgland, et~al.]{senior2020improved}
A.~W. Senior, R.~Evans, J.~Jumper, J.~Kirkpatrick, L.~Sifre, T.~Green, C.~Qin,
  A.~{\v{Z}}{\'\i}dek, A.~W. Nelson, A.~Bridgland \emph{et~al.}, ``Improved
  protein structure prediction using potentials from deep learning,''
  \emph{Nature}, vol. 577, no. 7792, pp. 706--710, 2020.

\bibitem[Wen et~al.(2020)Wen, Thibeau-Sutre, Diaz-Melo, Samper-Gonz{\'a}lez,
  Routier, Bottani, Dormont, Durrleman, Burgos, Colliot,
  et~al.]{wen2020convolutional}
J.~Wen, E.~Thibeau-Sutre, M.~Diaz-Melo, J.~Samper-Gonz{\'a}lez, A.~Routier,
  S.~Bottani, D.~Dormont, S.~Durrleman, N.~Burgos, O.~Colliot \emph{et~al.},
  ``Convolutional neural networks for classification of alzheimer's disease:
  Overview and reproducible evaluation,'' \emph{Medical image analysis},
  vol.~63, p. 101694, 2020.

\bibitem[Schulz et~al.(2020)Schulz, Yeo, Vogelstein, Mourao-Miranada, Kather,
  Kording, Richards, and Bzdok]{schulz2020different}
M.-A. Schulz, B.~T. Yeo, J.~T. Vogelstein, J.~Mourao-Miranada, J.~N. Kather,
  K.~Kording, B.~Richards, and D.~Bzdok, ``Different scaling of linear models
  and deep learning in ukbiobank brain images versus machine-learning
  datasets,'' \emph{Nature communications}, vol.~11, no.~1, p. 4238, 2020.

\bibitem[Yang et~al.(2024)Yang, Sullivan, Li, Fan, Ding, Shu, Guo, Paschou,
  Bao, Shen, et~al.]{yang2024multi}
X.~Yang, P.~F. Sullivan, B.~Li, Z.~Fan, D.~Ding, J.~Shu, Y.~Guo, P.~Paschou,
  J.~Bao, L.~Shen \emph{et~al.}, ``Multi-organ imaging-derived polygenic
  indexes for brain and body health,'' \emph{medRxiv}, pp. 2023--04, 2024.

\bibitem[Bai et~al.(1993)Bai, Yin, et~al.]{bai1993limit}
Z.-D. Bai, Y.-Q. Yin \emph{et~al.}, ``Limit of the smallest eigenvalue of a
  large dimensional sample covariance matrix,'' \emph{Ann. Probab}, vol.~21,
  no.~3, pp. 1275--1294, 1993.

\bibitem[Choi and O'Reilly(2019)]{choi2019prsice}
S.~W. Choi and P.~F. O'Reilly, ``Prsice-2: Polygenic risk score software for
  biobank-scale data,'' \emph{Gigascience}, vol.~8, no.~7, p. giz082, 2019.

\bibitem[Raudvere et~al.(2019)Raudvere, Kolberg, Kuzmin, Arak, Adler, Peterson,
  and Vilo]{raudvere2019g}
U.~Raudvere, L.~Kolberg, I.~Kuzmin, T.~Arak, P.~Adler, H.~Peterson, and
  J.~Vilo, ``g: Profiler: a web server for functional enrichment analysis and
  conversions of gene lists (2019 update),'' \emph{Nucleic acids research},
  vol.~47, no.~W1, pp. W191--W198, 2019.

\bibitem[Bai(2003)]{bai2003inferential}
J.~Bai, ``Inferential theory for factor models of large dimensions,''
  \emph{Econometrica}, vol.~71, no.~1, pp. 135--171, 2003.

\bibitem[Siletti et~al.(2023)Siletti, Hodge, Mossi~Albiach, Lee, Ding, Hu,
  L{\"o}nnerberg, Bakken, Casper, Clark, et~al.]{siletti2023transcriptomic}
K.~Siletti, R.~Hodge, A.~Mossi~Albiach, K.~W. Lee, S.-L. Ding, L.~Hu,
  P.~L{\"o}nnerberg, T.~Bakken, T.~Casper, M.~Clark \emph{et~al.},
  ``Transcriptomic diversity of cell types across the adult human brain,''
  \emph{Science}, vol. 382, no. 6667, p. eadd7046, 2023.

\bibitem[Marek et~al.(2018)Marek, Chowdhury, Siderowf, Lasch, Coffey,
  Caspell-Garcia, Simuni, Jennings, Tanner, Trojanowski,
  et~al.]{marek2018parkinson}
K.~Marek, S.~Chowdhury, A.~Siderowf, S.~Lasch, C.~S. Coffey, C.~Caspell-Garcia,
  T.~Simuni, D.~Jennings, C.~M. Tanner, J.~Q. Trojanowski \emph{et~al.}, ``The
  parkinson's progression markers initiative (ppmi)--establishing a pd
  biomarker cohort,'' \emph{Annals of clinical and translational neurology},
  vol.~5, no.~12, pp. 1460--1477, 2018.

\bibitem[Tzourio-Mazoyer et~al.(2002)Tzourio-Mazoyer, Landeau, Papathanassiou,
  Crivello, Etard, Delcroix, Mazoyer, and Joliot]{tzourio2002automated}
N.~Tzourio-Mazoyer, B.~Landeau, D.~Papathanassiou, F.~Crivello, O.~Etard,
  N.~Delcroix, B.~Mazoyer, and M.~Joliot, ``Automated anatomical labeling of
  activations in spm using a macroscopic anatomical parcellation of the mni mri
  single-subject brain,'' \emph{Neuroimage}, vol.~15, no.~1, pp. 273--289,
  2002.

\bibitem[Kelleher et~al.(2016)Kelleher, Etheridge, and
  McVean]{kelleher2016efficient}
J.~Kelleher, A.~M. Etheridge, and G.~McVean, ``Efficient coalescent simulation
  and genealogical analysis for large sample sizes,'' \emph{PLoS computational
  biology}, vol.~12, no.~5, p. e1004842, 2016.

\bibitem[Bickel et~al.(2009)Bickel, Ritov, and
  Tsybakov]{bickel2009simultaneous}
P.~J. Bickel, Y.~Ritov, and A.~B. Tsybakov, ``Simultaneous analysis of lasso
  and dantzig selector,'' \emph{AoS}, 2009.

\end{thebibliography}

\begin{IEEEbiographynophoto}{Amashi Niwarthana}
Amashi Niwarthana is a Ph.D. student at the College of Computing and Data Science, Nanyang Technological University (NTU), Singapore. Her research interests include multimodal learning, explainable artificial intelligence, and computational approaches to neurodegeneration, with a focus on integrating transcriptomics, proteomics, and neuroimaging data. Her prior work spans attention-based image reconstruction, graph neural networks, and machine learning for biomedical and sensing applications.
\end{IEEEbiographynophoto}

\begin{IEEEbiographynophoto}{Yves Samson Li}
Yves Samson Li received the B.Sc. degree in computer science from Nanyang Technological University (NTU), Singapore. His research interests lie at the intersection of data engineering, machine learning, and agentic AI, including multimodal models and explainable AI.
\end{IEEEbiographynophoto}

\begin{IEEEbiographynophoto}{Jagath C. Rajapakse}
Jagath C. Rajapakse is a Professor of Data Science at the College of Computing and Data Science, Nanyang Technological University (NTU), Singapore. He received the B.Sc. degree in electronics and telecommunication engineering from the University of Moratuwa, Sri Lanka. His research interests include brain imaging, computational and systems biology, and explainable and generative artificial intelligence. He has served as an Associate Editor for several IEEE Transactions, including the IEEE Transactions on Computational Biology and Bioinformatics, the IEEE Transactions on Neural Networks and Learning Systems, and the IEEE Transactions on Medical Imaging. He is a Fellow of the IEEE.
\end{IEEEbiographynophoto}

\clearpage
\section*{Supplementary Material}

\appendices

\section{Formal Assumptions}
\label{app:assumptions}

\begin{assumption}[Factor model identifiability]
\label{ass:factor}
The loading matrix $\Lambda \in \mathbb{R}^{R \times K}$ has rank $K$ and satisfies $R \ge 2K$. The noise $E(n)$ has $\mathbb{E}[E(n)] = 0$ and bounded operator norm $\|E(n)\|_{\mathrm{op}} \le \sigma_E \sqrt{R}$ almost surely. \end{assumption}

\begin{assumption}[Sparse polygenic architecture]
\label{ass:sparse}
Each $\gamma_k$ has support $S_k\subset[P]$ with $|S_k|\leq s$, $s\ll P$. Overlapping supports are permitted in the conditional regression analysis. 
\end{assumption}

\begin{assumption}[LD-bounded SNP design]
\label{ass:snp}
The columns of $\tilde{X}$ have empirical squared norm $N$. For each support $S_k$, the standardised genotype matrix satisfies the restricted eigenvalue condition $\|\tilde{X}v\|_2^2/N\geq\kappa^2\|v\|_2^2$ whenever $\|v_{S_k^c}\|_1\leq3\|v_{S_k}\|_1$~\citep{bickel2009simultaneous}. Conditional on $\tilde{X}$, the noise variables $\delta_k(n)$ are independent, mean-zero, and satisfy $|\delta_k(n)|\leq M$ almost surely.
\end{assumption}

\section{Power Analysis}
\label{sec:power}

With $N=101$ and $N=184$, detecting weak SNP-to-FC associations remains statistically challenging. Power for the centred signal gap $\Delta$ depends on its sampling distribution, for which a parametric power model is not established here. We therefore use the permutation tests in Section~4.1 of the main manuscript to assess the observed ADNI result rather than assigning fixed numerical power estimates to the cohorts.

\section{Heritability Calibration}
\label{app:heritability}

LD Score Regression~\citep{bulik2015ld} on PPMI yielded exploratory $\hat{h}^2\in[0.03,0.18]$ across FC edges (median 0.07). The limited cohort size and targeted SNP panel restrict the interpretation of these estimates.

At $N=600$, $K=5$, $s=50$, $P=5{,}000$, a reference value near $h^2\approx0.08$ was obtained by calibrating the sample-complexity argument against the synthetic generator's null and recovery behaviour. This value is specific to the generator, rather than a theoretical threshold for real cohorts. The sensitivity of the illustrative calibration to the design-conditioning parameter is shown below. Here $\kappa$ was approximated using sampled sparse supports of size $s=50$, rather than directly verifying the RE condition over the full cone.

\begin{table}[h]
\centering
\caption{Sensitivity of the illustrative synthetic heritability calibration to the design-conditioning parameter.}
\label{tab:threshold_sensitivity}
\small
\begin{tabular}{cc}
\toprule
$\kappa$ & Implied $h^2_{\min}$ at $N=600$ \\
\midrule
0.50 & 0.15 \\
0.75 & 0.11 \\
1.00 & 0.08 \\
1.25 & 0.06 \\
1.50 & 0.05 \\
\bottomrule
\end{tabular}
\end{table}

\section{Proxy Quality Estimation}
\label{app:proxy_quality}

We compute an exploratory PRS--FC association statistic as follows. Let $\tilde{Y}(n) = Y(n) - \bar{Y}_\mathrm{train}$ be the mean-centred FC matrix for subject $n$, vectorised to $\tilde{y}(n) \in \mathbb{R}^{R(R+1)/2}$. We compute the leading $K$ PCs of the matrix $[\tilde{y}(1) \cdots \tilde{y}(N)]^\top$ via SVD, giving scores $v_k(n)$ for $k = 1, \ldots, K$.
We then compute:
\begin{equation}
  \hat\rho^2_{\mathrm{PC}} = \max_{j \in [K_{\mathrm{PRS}}],\, k \in [K]}
  \mathrm{Corr}^2\!\bigl(z_j^{\mathrm{PRS}}, v_k\bigr),
\end{equation}
where $z_j^{\mathrm{PRS}}$ is the $j$-th standardised PRS score. This gives $\hat\rho^2 \approx 0.17$ (ADNI, $N=184$) and $\hat\rho^2 \approx 0.08$ (PPMI, $N=101$). Both values are computed on the full dataset before cross-validation and are exploratory associations, not estimates or bounds on correlation with the unobserved genetic factors. We include this computation in the released evaluation code.

\section{Synthetic Generator Specification}
\label{app:generator}

SNPs are simulated with \texttt{msprime} \citep{kelleher2016efficient} under a standard European demographic model ($N_e=10^4$, recombination rate $10^{-8}$, mutation rate $2\times10^{-8}$), producing realistic LD decay and U-shaped MAF spectra. FC matrices follow Eqs.~(1)--(3) of the main manuscript with $K=5$, $R=100$, $P=5{,}000$, $N=600$, and a positive diagonal offset $\psi$ chosen to favour positive-definite outputs under the random-noise model. A two-stage noisy feature adapter simulates imperfect SNP-to-region mapping; full ground truth (causal SNPs, effect sizes, loadings, factors) is stored with every generated dataset.

\section{Benchmark Validation Protocol}
\label{app:validation}

We validate 17 independent checks across 80 settings ($h^2 \in \{0, 0.1, 0.3, 0.6\} \times N \in \{100, 300\} \times$ 10 seeds); all 80 settings pass all 17 checks. The feature SNR of the realistic adapter preset is measured at $\bar{r}_\mathrm{feat}=0.66$, consistent with real-data annotation coverage.

\section{Factor Head Implementation Details}
\label{app:implementation}

The FRH wraps the base transformer without modifying it. At inference time only $\mathcal{L}_\mathrm{fc}$ is used (the FRH is discarded), so inference overhead is zero. The single-seed $\lambda$-sweep (Table~6 of the main manuscript) is exploratory; the primary ADNI results instead use $\lambda=0.01547$ selected from synthetic data alone. The synthetic benchmark results use $\lambda=0.10$. We recommend verifying $\mathrm{std}_n(z_\mathrm{target}) > 0.1$ per dimension before applying the FRH; this check is included in the released evaluation code.

\begin{table}[h]
\centering
\caption{Main hyperparameters. The FRH loss weight differs between the primary real-data and original synthetic experiments.}
\label{tab:hyperparams}
\small
\resizebox{\columnwidth}{!}{%
\begin{tabular}{llr}
\toprule
\textbf{Group} & \textbf{Parameter} & \textbf{Value} \\
\midrule
\multirow{6}{*}{Architecture}
  & Hidden dimension $D$          & 128  \\
  & Attention heads               & 8    \\
  & Transformer layers            & 4    \\
  & Feedforward dimension         & 512  \\
  & Dropout                       & 0.1  \\
  & Positional embeddings         & yes (pre-norm) \\
\midrule
\multirow{7}{*}{Training}
  & Batch size                    & 8    \\
  & Epochs                        & 60   \\
  & Optimiser                     & AdamW \\
  & Learning rate                 & $2 \times 10^{-4}$ \\
  & Weight decay                  & $1 \times 10^{-4}$ \\
  & Gradient clip                 & 1.0  \\
  & LR schedule    & Cosine with 10\% linear warmup \\
  & Early stopping (patience)     & 12 epochs \\
\midrule
\multirow{4}{*}{FRH}
  & $\lambda_{\mathrm{factor}}$   & 0.01547 (primary ADNI) / 0.10 (synthetic and original PPMI) \\
  & Supervision targets $K_{\mathrm{sup}}$ & 5 (synthetic, oracle) / 10 (real, PRS) \\
  & Target variance check         & $\mathrm{std}_n(z_{\mathrm{target}}) > 0.1$ per dimension \\
\midrule
\multirow{3}{*}{Evaluation}
  & Cross-validation folds        & 5    \\
  & Seeds                         & 5    \\
  & FC target space               & Fisher-$z$ ($\varepsilon = 10^{-5}$) \\
\bottomrule
\end{tabular}
}
\end{table}

\section{Genotyping Coverage Analysis}
\label{app:coverage}

PPMI's targeted panel covers 35.6\% of TDEP SNPs (with 29.7\% concentrated on chromosome 4/SNCA), while ADNI achieves 67.5\%. The near-zero mean pairwise subject correlations in SNPEnSe features (PPMI: $-0.0095$; ADNI: $-0.0051$) do not by themselves establish that the representation has zero between-subject variance. They motivate further assessment of the feature representation alongside the sample-size limitations.

\section{Proof of Theorem~1 in the Main Manuscript}
\label{app:proof}

\paragraph{Reduction to standard sparse regression.}
For each $k$, the observed factor response is $z_k=\tilde{X}\gamma_k+\delta_k$. The genetic component $z_k^{\mathrm{gen}}=\tilde{X}\gamma_k$ is noiseless by definition. We use the Lasso estimator $\hat\gamma_k=\arg\min_b\{\|z_k-\tilde{X}b\|_2^2/(2N)+\mu\|b\|_1\}$.

\paragraph{Single-factor recovery.}
Conditional on the standardised SNP design, Hoeffding's inequality and $\|\tilde{X}_j\|_2^2=N$ imply
\begin{equation}
\Pr\!\left(\left|\frac{\tilde{X}_j^\top\delta_k}{N}\right|>t\mid\tilde{X}\right)\le2\exp\!\left(-\frac{Nt^2}{2M^2}\right).
\end{equation}
With $t=M\sqrt{2\log(2PK/\alpha)/N}=\mu/2$, a union bound over the $P$ columns and $K$ regressions gives $\|\tilde{X}^\top\delta_k/N\|_\infty\le\mu/2$ simultaneously with probability at least $1-\alpha$.

For $v=\hat\gamma_k-\gamma_k$ and $S=S_k$, the basic Lasso inequality then yields
\begin{equation}
\frac{\|\tilde{X}v\|_2^2}{2N}+\frac{\mu}{2}\|v_{S^c}\|_1\le\frac{3\mu}{2}\|v_S\|_1.
\end{equation}
Consequently, $\|v_{S^c}\|_1\le3\|v_S\|_1$, and the restricted eigenvalue assumption applies. Using $\|v_S\|_1\le\sqrt{s}\|v\|_2$ gives
\begin{equation}
\kappa^2\|v\|_2^2\le\frac{\|\tilde{X}v\|_2^2}{N}\le3\mu\sqrt{s}\|v\|_2,
\end{equation}
proving the bound in Theorem~1 of the main manuscript.

\paragraph{Joint recovery over $K$ factors.}
The probability statement holds simultaneously for all $K$ factor regressions by the union bound above; neither independence of the regressions nor disjoint supports are needed. This conditional result concerns observed factor responses and does not supply a Stage-A or end-to-end FC recovery guarantee. $\square$

\section{Additional Experimental Checks}
\label{app:additional_checks}

\paragraph{Extended synthetic sample-size sweep.}
At $\sigma_E=0.05$ and $\lambda=0.10$, the extended simulations give the following $\Delta$ values (units of $10^{-3}$, mean$\pm$std over five seeds):
\begin{table}[h]
\centering
\caption{Synthetic signal gap $\Delta$ across sample sizes and heritabilities ($\lambda=0.10$).}
\label{tab:extended_synth}
\small
\resizebox{\columnwidth}{!}{%
\begin{tabular}{lcccc}
\toprule
$N$ & $h^2=0$ & $h^2=0.20$ & $h^2=0.40$ & $h^2=0.60$ \\
\midrule
600 & $-1\pm3$ & $6\pm3$ & $11\pm3$ & $13\pm4$ \\
1,000 & $0\pm3$ & $8\pm3$ & $12\pm3$ & $17\pm3$ \\
2,000 & $0\pm3$ & $8\pm3$ & $13\pm4$ & $17\pm3$ \\
\bottomrule
\end{tabular}
}
\end{table}
The null results remain near zero, while improvements between $N=1{,}000$ and $N=2{,}000$ are limited; the cause of the plateau has not been isolated.

\paragraph{Architecture sensitivity.}
At the primary ADNI endpoint ($R=11$, $\lambda=0.01547$), varying depth or width gives mean $\Delta$ values of 0.00312 (2 layers, $D=128$), 0.00379 (4 layers, $D=128$), 0.00345 (6 layers, $D=128$), 0.00343 (4 layers, $D=64$), and 0.00375 (4 layers, $D=256$). All five means are positive, though the small effects and five-seed setting do not establish significance for individual configurations.

\section{Additional Remarks}
\label{app:corollaries}

\paragraph{Remark (Instrumental shift).}
Changes in noise level or population FC baseline may affect the centred correlation within each cohort. Within-cohort shuffle controls help identify subject-specific pairing information but do not guarantee cancellation of scanner effects in $\Delta$.

\paragraph{Remark (Genetic shift).}
Within-cohort permutation preserves the marginal genetic-feature distribution while breaking its pairing with FC. It does not automatically remove ancestry, diagnosis, or acquisition confounding if subjects are not exchangeable. These effects require further sensitivity analyses.

All experiments were run on a single NVIDIA A100 (40GB); the full synthetic benchmark ($80$ settings $\times$ $5$ seeds) took approximately 1 GPU-hour; real-data experiments took approximately 8 GPU-hours.

\end{document}